\documentclass[12pt]{article}

\usepackage[english]{babel}
\usepackage[utf8]{inputenc}
\usepackage{amsmath}
\usepackage{amsthm} 
\usepackage{empheq}
\usepackage{amssymb}
\usepackage{graphicx} 
\usepackage[font=small, width=1.1\textwidth]{caption}

\usepackage{cancel} 
\usepackage{relsize} 

\usepackage{mdframed} 
\usepackage{framed} 
\usepackage[most]{tcolorbox} 
\tcbuselibrary{breakable}

\usepackage{booktabs} 
\usepackage{multicol} 

\usepackage{abstract} 

\usepackage{natbib}

\usepackage{lineno} 
\newcommand*\patchAmsMathEnvironmentForLineno[1]{%
  \expandafter\let\csname old#1\expandafter\endcsname\csname #1\endcsname
  \expandafter\let\csname oldend#1\expandafter\endcsname\csname end#1\endcsname
  \renewenvironment{#1}%
     {\linenomath\csname old#1\endcsname}%
     {\csname oldend#1\endcsname\endlinenomath}}%
\newcommand*\patchBothAmsMathEnvironmentsForLineno[1]{%
  \patchAmsMathEnvironmentForLineno{#1}%
  \patchAmsMathEnvironmentForLineno{#1*}}%
\AtBeginDocument{%
\patchBothAmsMathEnvironmentsForLineno{equation}%
\patchBothAmsMathEnvironmentsForLineno{align}%
\patchBothAmsMathEnvironmentsForLineno{flalign}%
\patchBothAmsMathEnvironmentsForLineno{alignat}%
\patchBothAmsMathEnvironmentsForLineno{gather}%
\patchBothAmsMathEnvironmentsForLineno{multline}%
}

\title{\textbf{\LARGE{Proofs and refutations}} \\ \textbf{\large{Notes on the selectional Price equation}}}
\author{ \normalsize{Pradeep Pillai$^{\dagger}$}\\
\normalsize{$^{\dagger}$Corresponding author email: pradeep.research@gmail.com} }

\date{}

\begin{document}


  \maketitle
\begin{abstract} \noindent 
The Price equation has been used for over half a century as an identity to partition and classify evolutionary and ecological changes into broad descriptive categories. At the most fundamental level is the \emph{variational} form of the Price equation, which partitions total property change, $\Delta\phi$, into variational change, $V$ (change due to the variable growth of different parts of the system) and transformational change, $T$ (direct changes in the properties themselves): $\Delta\phi=V+T$. The original classic or \emph{selectional} form of the Price equation partitions changes in the average property or trait value due to evolution, $P$, into selection, $S$ (covariance of the per capita property and fitness of the different elements), and the average  transformation effect, $\overline{T}$: $P=S+\overline{T}$. It was previously demonstrated \citep{pillai_26} that all the partitioned changes represented by $V$, $S$, and $T$ are non-identifiable and thus non-measurable without knowing the full path of change for every entity in the system. Here we prove that for the  \emph{selectional} Price equation the \emph{total} evolutionary change $P$ is also  non-identifiable, which means that  \emph{all} the terms on both sides of the expression $P=S+\overline{T}$  are non-measurable. Since none of the terms in the selectional Price equation can be quantified \emph{a priori}, we claim that the standard form of the Price equation used in the current literature is not, properly speaking, an identity, and cannot be used to  measure or partition total evolutionary change. We show that the use of causal models or the introduction of biological realism into Price equation studies will not solve or bypass this non-identifiability and non-measurability issue.
\end{abstract}



\section*{Introduction}

The Price equation \citep{price_70,price_72,pillai.gouhier_18, pillai_26}  can be seen as a simple statement partitioning some total change in a system's  property value into two descriptive categories: one based on the growth in the number of the entities composing the system, \emph{variational change} $V$, and another based on the changes in the property itself, \emph{transformational change} $T$ \citep[][]{lewontin_85, pillai.gouhier_18, pillai.gouhier_19,pillai_26}. For a system composed a set of $n$ entities (e.g., species or groups), where  $\phi_i$ is the property value of the $i$th entity, the total property value of the system will be $\phi=\sum_i^n  \phi_i$. Assuming that the $i$th entity (e.g., group or species) is itself composed of an $x_i$ number of individuals (or subunits), each with a per capita property value $\varphi_i$, then  $\phi_i=x_i\cdot\varphi_i$.  Taking $\phi'$ as the final total property state of the system and $\phi_0$ as the initial state, gives the net change of the total property value: $\Delta \phi =\phi'-\phi_0$.  

For initial and final states given by $(x_{0_i}, \varphi_{0_i}$) and $(x'_{_i}, \varphi'_{_i})$, respectively,  we have $\Delta \phi_i = x'_{i} \varphi'_{i}  - x_{0_i} \varphi_{0_i}$.  One approach to deriving the Price equation is to take the expression for $\Delta \phi_i$ and then using simple algebra obtain $\Delta (x_i\varphi_i) = \Delta x_i \cdot \varphi_i +  x_i\cdot \Delta\varphi_i  + \Delta x_i \cdot\Delta \varphi_i$. This expression, which can be considered the finite or discrete version of the product rule, can be simplified as 
\begin{align} \label{eq:price_foundation}
  \Delta \phi \;=\; \sum_i \Delta \phi_i \,&=\, \;\; \sum_i \varphi_{0_i}  \left( \Delta x_i \right) \;\; +\;\; \sum_i x'_{i}  \left( \Delta \varphi_i \right) \\
  \;&=\; \;\;\; \qquad \quad V \qquad + \qquad \quad T .
\end{align}
We will refer to expression \eqref{eq:price_var_true} as the \emph{fundamental or variational} Price partitioning. This equation, which is the foundation underlying all Price partitioning, splits total system change into two components, variational change $V$, and transformational change $T$ \citep[][]{lewontin_85, pillai.gouhier_18, pillai.gouhier_19}.  \emph{Variational} change in the system represents the part of the total change that is due to variable growth or reproduction of the entities (e.g., species or groups) in the population, $V=\sum_i \varphi_{0_i} ( \Delta x_i )$. The second term gives the \emph{transformational} change representing effects arising from any additional changes that are not attributable to individual growth rates, including direct changes in the properties themselves over time, such as those arising from development or biological interactions, $T =\sum_i  x'_{i} ( \Delta \varphi_i )$.

Eq. \eqref{eq:price_foundation} is the standard way of representing the variational Price equation and is the basis for  all biodiversity studies that claim a link to the Price partitioning formula. However, a problem becomes immediately apparent when one realizes that $\Delta (x_i\varphi_i)$ can be partitioned into any number of alternative forms for variational and transformational change, the most immediately obvious alternative being $ V= \sum_i \varphi'_{i} \, ( \Delta x_i )$ and $T= \sum_i x_{0_i}( \Delta \varphi_i )$ \citep[][]{pillai_26}. This problem points to the fact that, although $\Delta \phi$ represents a change in a \emph{state function}, the true changes represented by $V$ and $T$ are \emph{path functions}, such that their proper quantification requires knowing the full path or trajectory of system change, and not just the initial and final states of the system. For any given  $\Delta \phi$  there are a potentially infinite number of partitions depending on the path $C_i$ taken by each entity in the system \citep{pillai_26}, which means that the correct expression for the variational Price partitioning equation will be
\begin{align} \label{eq:price_var_true}
  \Delta \phi_{\mathrm{total}}  \;\;&=\;\; \color{red}\underbrace{\color{black} \mathlarger{\sum}_i \int_{C_i} \frac{\partial \phi_i (x_i, \varphi_i)}{\partial x_i} \, dx_i }_{\substack{ \text{Variational change,}  \\ \text{V} } } \color{black} \;\;\;+\;\;\; \color{blue}\underbrace{\color{black} \mathlarger{\sum}_i \int_{C_i} \frac{\partial \phi_i(x_i, \varphi_i)}{\partial \varphi_i}\, d\varphi_i }_{\substack{ \text{Transformational change,} \\ \text{T} } } . 
\end{align}

The variational and transformational changes quantified  in Eq. \eqref{eq:price_foundation} can be understood as holding in special or exceptional cases, particularly when all system change occurs in a strict sequential order: first variational change, then transformational change, or $V\rightarrow T$, with strict separation and independence of both variation and transformation.
 
While the general form of the variational Price partitioning is given by Eq. \eqref{eq:price_var_true}, the Price equation in its original form, and in the form it is usually used in evolutionary theory -- which we label the \emph{selectional} Price equation \citep[see][]{pillai_26} -- is derived by first taking the averages of the variational and transformational changes when system change is assumed to occur in strict sequential order $V\rightarrow T$ (Eq. \eqref{eq:price_foundation}). The original or classic form of the \emph{selectional} Price equation only considers the portion of the variational change that can be attributed to selection, as measured by the covariance between property/trait value and  fitness (change in numbers of entities). 

If the averages of $V$ and $T$ are taken across the total initial number of \emph{individuals} ($\sum_i x_{0_i}$), and if we reframe changes in abundances, $x$, in terms of  \emph{fitness}, $w$ (where $w_i=  x'_i / x_{0_i}$ for the $i^{th}$ group, and where the average fitness, $\overline{w}$, is defined as $\overline{w}= \sum_i (x_{0_i}\cdot w_i )/ \sum_i x_{0_i} = \sum_i x'_i / \sum_i x_{0_i}$), then with some algebraic rearrangement we get the classic (or original) form of the selectional Price equation,
\begin{align}\label{eq:price_classic}
       \overline{w} \left( \overline{ w_{_\mathrm{rel}}  \, \varphi'}  -   \overline{\varphi_0} \right)   \; &=  \;  \mathrm{Cov}\left[ W ,\, \Phi_0 \right]   \; +\; \mathbb{E} \left[  W \cdot \Delta \Phi \right]  , 
\end{align}
where both $W$ and $\Phi$ represent the random variables for fitness and per capita property value, respectively, and where relative fitness is $w_{\mathrm{rel}} = w_i/\overline{w}$. 

The expression for the classic \emph{selectional} Price equation above represents a very specific partition,
\begin{align}\label{eq:price_classic_sel}
       P^*  \; &=  S^*  \; +\; \overline{T^*}, 
\end{align}
where the total change on the LHS is a function of the change in the average property value, $P^* = \overline{w}\,( \overline{w_{_\mathrm{rel}}  \, \varphi'}  -   \overline{\varphi_0} )$, while on the RHS the covariance term gives the selection effect, $S^*=  \mathrm{Cov}[ W ,\, \Phi_0 ]$, and the average transformational effect is given by $\overline{T^*} = \overline{w\cdot \Delta\varphi}$. Because these expressions were derived by implicitly assuming a particular system trajectory, specifically, variational change then transformational change ($V\rightarrow T$), we use asterisks to indicate that the expressions in the classic form of the selectional Price equation represent path-specific quantities \citep{pillai_26}. Because of this path-specificity, the classic form of the selectional Price equation cannot properly quantify the selectional or transformational changes that may have actually occurred in the system. 

Just as we have general expressions for the true $V$ and $T$ terms in the variational Price equation (Eq. \eqref{eq:price_var_true}),
\begin{align}\label{eq:general_price_var}
       \Delta \phi  \; &=  V  \; +\; T,
\end{align}
we would like to find general path-dependent expressions for the true values of $S$ and $\overline{T}$ in the selectional Price equation,
\begin{align}\label{eq:general_price_sel}
       P  \; &=  S \; +\; \overline{T}. 
\end{align}

The path-dependency of the partitioned changes in the selectional Price equation is similar to the path-dependency of $V$ and $T$ in the variational partitioning. However, unlike the variational partitioning of total change $\Delta \phi$,  the true values of $S$ and $\overline{T}$ being path-dependent results in the total evolutionary change $P$ also being path-dependent, and thus  non-measurable with only the initial and final states of the system. What this implies is that the selectional Price equation, whether in its general or original classic form,  should not be considered an identity in any proper sense of the word.  

It should be noted that the partitioned terms $S$ and $\overline{T}$ represent broad descriptive categories of change, not specific causal factors or mechanisms; a variety of biological mechanisms or processes can be subsumed under each category. Furthermore, switching the resolution at which the analysis of change is being carried out -- that is, switching the level at which entities of interest are resolved  (e.g., moving the focus from species to subpopulations) -- can allow one to re-attribute or reassign  quantities between the descriptive categories of $S$ and $\overline{T}$. 

Below we present several notes and proofs on the selectional Price equation for analysis and discussion. We will demonstrate how  all the Price equation terms are non-identifiable, and will also argue that, because $S$ and $\overline{T}$ are  \emph{descriptive categories} of change, using causal models to account for various biological factors or mechanisms will not allow one to bypass the non-identifiability issues we have outlined.


\setcounter{section}{0} \renewcommand{\thesection}{\S\arabic{section}}
\setcounter{equation}{0} \renewcommand{\theequation}{\thesection.\arabic{equation}}

\section{General form of the selectional Price equation, $P=S+\overline{T}$} \label{note_gen_price}
\paragraph*{Here we write out the true expressions for the total evolutionary change, $P$, and for the path-dependent terms for selection and transformation (path functions $S$ and $\overline{T}$), that define the general form of the selectional Price equation $P= S + \overline{T}$.} \phantom{text}

The derivation of the general selectional Price expression can be found simply by starting with the fundamental (variational) partition  of the Price equation, $\Delta \phi = V + T$ that we saw in Eq. \eqref{eq:price_var_true}.  To write out the expressions for the terms in the general selectional Price equation we can start by first parameterizing the state variables seen in Eq. \eqref{eq:price_var_true}, $x_i(t)$ and $\varphi_i(t)$, as functions of a parameter $t$,    
\begin{align} \label{eq:price_parameterized}
  \Delta \phi  \;\;&=\;\; \sum_i \int_{C_i}  \, \varphi_i(t) \; \frac{d x_i(t)}{dt}\, dt \;\;\;+\;\;\; \sum_i \int_{C_i} x_i(t)\;\frac{d \varphi_i(t)}{dt}\, dt ,
\end{align} 
(where $x_{0_i} \leq x_i(t) \leq x'_i$ and $\varphi_{0_i} \leq \varphi_i(t) \leq \varphi'_i$ for $t\in [t_0, t_f]$).

The average of both sides of the fundamental (variational) partition (with respect to the total initial number of individuals, $N$) is 
\begin{align} 
      \overline{\Delta \phi} \; &\;=\;   \; \overline{V} \; + \; \overline{T}. \notag 
\end{align}

We can state the variational and transformational changes as averages by dividing by the total number of individuals,  $N=\sum_n x_{0_i}$, across all $n$ groups (with the initial relative frequency of group $i$ being $f_i = \frac{x_{0_i}}{N}$), while also replacing the variable for abundance $x_i(t)$ with that for fitness $w_i(t) =x_i(t)/x_{0_i}$,
\begin{align} \label{eq:price_var_ave}
  \overline{\Delta \phi}  \;\;&=\;\; \frac{1}{N}\, \sum_i \int_{C_i}  \, x_{0_i}\,\varphi_i(t) \; \frac{d x_i(t)}{dt}\, dt \;\;\;+\;\;\; \frac{1}{N}\, \sum_i \int_{C_i} x_{0_i}\, w_i(t)\;\frac{d \varphi_i(t)}{dt}\, dt , \notag \\
  \;\;&=\;\; \phantom{\frac{1}{N}\,} \sum_i \int_{C_i}  \, f_i\,\varphi_i(t) \; \frac{d w_i(t)}{dt}\, dt \;\;\;+\;\;\; \phantom{\frac{1}{N}\,} \sum_i \int_{C_i} f_i\, w_i(t)\;\frac{d \varphi_i(t)}{dt}\, dt .
\end{align} 

The generalized Price equation selection term is the covariance component of $\overline{V}$ (first term on the RHS of Eq. \eqref{eq:price_var_ave}), and can be found by first recalling that the covariance of two random variables $X$ and $Y$ can be expressed as $\mathbb{E}[Y(X-\overline{X})]$. This allows us to isolate the term expressing the covariance between the property/trait value $\varphi$, and the instantaneous fitness $\frac{dw_i(t)}{dt}$, 
\begin{align} \label{eq:variational_ave}
      \frac{1}{N}V &\,=\,    \, \sum^n_i f_i  \, \int^{t_f}_{t_0} \varphi_i(t) \left( \frac{dw_i(t)}{dt} \,-\,  \sum^n_{k=1} f_k \, \frac{dw_k(t)}{dt}\right) dt \notag \\
      &\qquad\qquad\qquad\qquad\qquad\qquad +\; \sum^n_i f_i \;\int^{t_f}_{t_0}  \varphi_i(t) \, \sum^n_{k=1} f_k \, \frac{dw_k(t)}{dt} dt .
\end{align}
The first term on the RHS of Eq. \eqref{eq:variational_ave} above gives the generalized Price selection term,
\begin{align}\label{eq:general_S}
      \substack{ \text{Selection}\\ \text{effect} }  \,&=\,S \,=\, \sum^n_i \int^{t_f}_{t_0} f_i\,\varphi_i(t) \left(\; \frac{dw_i(t)}{dt} \,-\,  \sum^n_k f_k\,\frac{dw_k(t)}{dt}\right) dt ,
\end{align}
while the second term on the RHS of Eq. \eqref{eq:price_var_ave} gives the expression for average transformational change, $\overline{T}$,
\begin{align} \label{eq:general_T}
      \overline{T} \,&=\, \sum_i f_i\;\int^{t_f}_{t_0} w_i(t)\;\frac{d \varphi_i(t)}{dt}\, dt .
\end{align}
When the system's trajectory follows along the path $V\rightarrow T$ the expressions above yield the classic Price selection term  $S^* = \mathrm{Cov}\left[ W ,\, \Phi_0 \right]$, and the classic transformation term $\overline{T^*} = \overline{w\,\Delta \varphi}$. 

The expressions for $S$ and $\overline{T}$ allow us to state the general expression for the selectional Price equation  
\begin{align} \label{eq:general_P}
      P \; &\;=\;   \qquad S \qquad + \qquad \overline{T}, \notag \\
       &\;=\;      \, \sum^n_i f_i  \, \int^{t_f}_{t_0} \varphi_i(t) \left( \frac{dw_i(t)}{dt} \,-\,  \sum^n_{k=1} f_k \, \frac{dw_k(t)}{dt}\right) dt \notag \\
       &\qquad\qquad\qquad\qquad\qquad\qquad +\; \sum_i^n f_i\;\int^{t_f}_{t_0} w_i(t)\;\frac{d \varphi_i(t)}{dt}\, dt.
\end{align}

The function that expresses the total shift in the average property/trait value due to evolution is then, in general, given by $P$:
\begin{align} \label{eq:general_P_LHS}
      P \;\;=\;   \;\; \overline{\Delta \phi} \;\;\; - \;\;\; \sum^n_i f_i \;\int^{t_f}_{t_0}  \varphi_i(t) \, \sum^n_{k=1} f_k \, \frac{dw_k(t)}{dt} dt. 
\end{align}

\setcounter{equation}{0} \renewcommand{\theequation}{\thesection.\arabic{equation}}

\section{Inability of biological models to bypass the \\non-measurability issue} \label{note_causal_model}

\paragraph*{The partitioned terms in the selectional Price equation represent descriptive categories based on the changes in the state variables for abundance and property. As a result, these categories classifying different types of change will subsume a wide variety of potential biological or causal mechanisms. Introducing biological models or assumptions to further split or transfer quantities between categorical terms will only serve to transfer the incorrect quantities associated with the original expressions to the new terms} \phantom{text}

Both of the general terms $S$ and  $\overline{T}$ in the selectional Price equation describe path-dependent change and suffer from a non-identifiability and non-measurability problem that cannot be circumvented by any mathematical or deductive methods. This includes the use of causal models to specify biological (or other) processes that may be driving selectional and transformational changes. In the classic form of the Price partitioning, because the terms $S^*$ and  $\overline{T^*}$  only represent broad \emph{descriptive categories} of change, causal models and Price equation extensions have been developed as a way to further specify and apportion changes according to possible underlying mechanisms, as well to shift or redistribute assigned changes between the partitioned terms based on such mechanisms. The use of these approaches can allow not only a richer understanding of how evolutionary change can be broken down and assigned to possible biological factors, but also an understanding of how, at one level of abstraction, changes assigned to one category (for example $\overline{T^*}$) can be reassigned to another (e.g., selection $S^*$) when biological realism is taken into account, or when the entities under analysis are defined and resolved at a different scale (as in the study of altruism or the different levels of selection).  

At first glance the use of causal models may appear to offer a resolution to the issue of the non-identifiability of the true $S$ and  $\overline{T}$. However, attempts at incorporating causal models or biological realism in order to better grasp or further refine our understanding of potential causes of $S^*$ or  $\overline{T^*}$ in past studies have all relied on the same unexamined assumption that the functional relationship between changes in fitness, $w$, and changes in property value, $\varphi$, are defined by the curve $V\rightarrow T$ \cite[see, for example,][for an extensive set of case studies]{frank_97}. Causal modelling or inference can help further breakdown and assign biological factors to the changes defined by $S^*$ and $\overline{T^*}$, but they still presuppose that $S^*$ and $\overline{T^*}$ represent real quantified changes, which can then be meaningfully divided \citep{frank_97, okasha.otsuka_20}. The classic partitioned terms are always assumed \emph{a priori} in such studies as the basis on which causal factors are to be assigned, thus any attempt at extending the Price equation by applying biological realism or causal models will involve an exercise in splitting up what are in reality unknown or non-identifiable quantities.  It bears noting that it is the non-identifiability of the descriptive categories of selection and transformation that is problematic for measurement, not the identifiability of the particular causal mechanism or biological processes. 

The same holds for using causal models that shift or reassign quantities between $S^*$ and  $\overline{T^*}$. To see this, consider the claim that the transformational term might also include effects attributable to selection.  By  splitting $\overline{T^*}$ into a covariance subcomponent and a product of means \citep{godfrey-smith_07,okasha.otsuka_20}, we can rewrite $P^*$ as  
\begin{align} \label{eq:maximum_selection}
  P^* \;&=\;  \mathrlap{ \color{red}\overbrace{\color{black} \vphantom{\Bigg()}  \phantom{\mathrm{Cov}[W, \Phi'] \,+\, \mathrm{Cov}[W, \Delta\Phi] }   }^{\substack{\Large{\text{\vphantom{\big()} Maximum Selection effect}}}} }\mathrm{Cov}[W, \Phi_0] \,+\,  \color{black} \color{blue}\underbrace{\color{black} \vphantom{\Bigg()} \mathrm{Cov}[W, \Delta\Phi] \;+\; \overbrace{\vphantom{\Bigg()} \overline{w}\cdot \overline{\Delta\varphi}}^{\text{\vphantom{\big()} Residual}}}_{\substack{\Large{\text{\vphantom{\big()}Transformational effect,}}\\ \Large{\text{$\overline{T^*}$}} } }     
\end{align}
(where $\Delta \Phi$ represents the random variable for the change in per capita property value). The sum of the two covariance terms on the RHS  gives $\mathrm{Cov}[W,\Phi']$, where $\Phi'$ is the random variable for the final per capita property. This sum was labelled by \citet{okasha.otsuka_20} as ``the difference made by selection" as it was believed to allow one to causally infer selectional effects. We will consider the expression here to represent the maximum (or upper bound) of change that is \emph{potentially} attributable to selection at a given level of entity resolution (e.g., individuals, groups, populations, etc.), since  the transformational covariance term can still include effects completely unrelated to selection. 

There are a couple of things that are notable about this formulation of $P^*$ for causal inference purposes. (i) The first is that the sum of the variational change's covariance term, $S$, and the transformational covariance term in Eq. \eqref{eq:maximum_selection}, will always, in general, sum to $\mathrm{Cov}[W,\Phi']$, regardless of the path of system change (for proof of path-independence see Box 1 in Note \ref{note_max_selection} below). As such, the maximum  selection possible for any system is simply the trivial quantity $\mathrm{Cov}[W,\Phi']$, which is nothing more than the covariance of the final observed property and total change observed. If all one needed was to measure the maximum selection possible using a definitional convention such as this, then the selectional Price partitioning would be rendered moot. 

(ii) The other notable point is that even if we were to use biological models to try to separate out and establish measurable path-independent terms, like the maximum selection effect, other effects would still, in general, remain non-identifiable.   Since the maximum selection effect is path-independent (a change in a state variable) it can be defined for the general selectional Price partitioning expression. However, despite the maximum selection effect being independent of the system's path, the other two terms in this example ---  $\overline{T}$ (which now potentially overlaps with the maximum selection term), and the Residual term --- might still both be path-dependent. The problem of the path-dependency of all the other partitioned terms will still not have been resolved.

In fact, if the total change in the general Price equation $P$ (in addition to the partitioned terms $S$ and  $\overline{T}$) is also a path function, then even if we were to successfully use biological assumptions or causal models to define a path-independent expression for one of the  subcomponents of change, any other remaining subcomponents will, \emph{by necessity}, have to remain non-identifiable and thus non-measurable. To see why this is the case, consider a path function $F$ that is equal to the sum of two other functions $G$ and $H$. If we were able to determine or establish (through causal modelling) $G$ as a path-independent function of a set of underlying state variables $\mathbf{x}= (x_1, x_2, \ldots, x_n)$, such that $G=\Delta g(\mathbf{x})$, it would still have to be the case that the other function $H$ will be path-dependent and unknowable. Otherwise, if it were possible to somehow also define $H$ as path-independent, then $F$ would be equal to $F= \Delta g(\mathbf{x}) + \Delta h(\mathbf{x}) = \Delta (f+g)(\mathbf{x})$, which would make $F$ a function representing a change in state, contradicting our initial assumption of path-dependency. 

As it turns out,  the total evolutionary change $P$ is, in fact, path-dependent, and thus non-measurable without knowing the full path of system change (see Note \ref{note_nonmeasurable_P} below for proof of the non-identifiability of $P$).  This means that each and every one of the terms on both sides of the general selectional Price equation is non-measurable. Consequently, the \emph{foundational} issue of non-measurability for all terms in the Price equation will extend to all possible sub-partitioning or redistribution schemes that arise when attempting to apply causal models to the general selectional Price equation. 

\setcounter{equation}{0} \renewcommand{\theequation}{\thesection.\arabic{equation}}

\section{Maximum effect attributable to selection} \label{note_max_selection}

\paragraph*{The maximum selection effect, defined as the maximum possible quantity of change that can be attributed to selection at a given level of entity resolution, will always be the sum of the covariance component of the the variational change (selection effect, $S$) and the covariance component of the transformational change $\overline{T}$, regardless of the systems path.} \phantom{text}

In order to quantify the total possible effect that can be attributed to `selection' (defined as the total covariance between changing fitness and changing property values) at a given level of entity resolution, we can simply sum up the covariance components from the general selectional Price equation, $P$, which includes the selection effect $S$, and the covariance subcomponent of $\overline{T}$, which can be derived from the $\overline{T}$ term in Eq. \eqref{eq:general_T} in a similar way that $S$ was from $\overline{V}$ (see derivation in Note \ref{note_gen_price}): 
\begin{align} 
      S \; &\,=\,   \sum^n_i f_i  \, \int^{t_f}_{t_0} \varphi_i(t) \left( \frac{dw_i(t)}{dt} \,-\,  \sum^n_{k=1} f_k \, \frac{dw_k(t)}{dt}\right) dt, 
\end{align}
\begin{align} \label{eq:T_cov}
      \substack{ \text{$\overline{T}$ covariance }\\ \text{term} } &\,=\,  \sum^n_i f_i  \, \int^{t_f}_{t_0} w_i(t) \left( \frac{d\varphi_i(t)}{dt} \,-\,  \sum^n_{k=1} f_k \, \frac{d\varphi_k(t)}{dt}\right) dt. 
\end{align}
Fitness is defined simply as the abundance, $x(t)$, at $t$ divided by the initial abundance, $x_0$, at $t_0$: $w(t)= x(t)/x_0$. Similarly, the \emph{final} fitness associated with the total system change is the final abundance $x'=x(t_f)$ at $t_f$ divided by the initial abundance: $w= x'/x_0$. 

With these definitions in mind, we can also define the maximum possible effect (upper bound) that is potentially attributable to selection (for a given level of entity resolution) as being the total covariance between changes in fitness $w(t)$ and changes in property value $\varphi (t)$, integrated across the entire path of system change (i.e., across the interval  $[t_0,\,t_f]$).

\newcounter{savenumber}
\renewcommand{\theequation}{P1.\arabic{equation}}
\begin{tcolorbox}[breakable, enhanced] \label{proof1}
    \centerline{\textbf{Box 1}} 
    \centerline{\textbf{Proof: }}
    \centerline{\textbf{Path-independency of maximum selection effect}}
\newtheorem{proposition}{Proposition}
\allowdisplaybreaks
\begin{proposition} For  $n$ groups (with an aggregate total of $N$ individuals), the maximum potential effect that can be attributed to selection arising from a change of state in some total property value, $\Delta \phi$,  will simply be the covariance of the final fitness, $w$, and the final property or trait value, $\varphi'$ (i.e., $\mathrm{Cov}[W, \Phi']$), regardless of the path of system change. Furthermore, this maximum possible selection effect will also be equivalent to the sum of the covariance subcomponents of both $\overline{V}$ and $\overline{T}$.
\end{proposition}

\setcounter{savenumber}{\value{equation}}\setcounter{equation}{0}%
\begin{proof}
  We prove here the case where all changes occur along a continuous path. The piecewise case is a trivial extension of this result.  

  The sum of the selection term, $S$, and the covariance of $\overline{T}$ term can be written out as 
  \begin{align}  
      S  +\, \substack{ \text{covariance }\\ \text{term of} }\,\overline{T} \, &=   \sum^n_i f_i  \, \int^{t_f}_{t_0} \varphi_i(t) \left( \frac{dw_i(t)}{dt} \,-\,  \sum^n_{k=1} f_k \, \frac{dw_k(t)}{dt}\right) dt \notag \\
      &\qquad\qquad\quad +\;   \sum^n_i f_i  \, \int^{t_f}_{t_0} w_i(t) \left( \frac{d\varphi_i(t)}{dt} \,-\,  \sum^n_{k=1} f_k \, \frac{d\varphi_k(t)}{dt}\right) dt, \label{eq:proof_sum_cov} \\
      &\,=\, \sum^n_i f_i  \, \int^{t_f}_{t_0} \left[ \left( \varphi_i(t)  \frac{dw_i(t)}{dt} + w_i(t) \frac{d\varphi_i(t)}{dt} \right) \right.  \notag \\
      &\qquad\qquad\qquad \left. -\sum^n_i f_i \sum^n_k f_k \left(\varphi_i(t)  \frac{dw_k(t)}{dt} + w_i(t) \frac{d\varphi_k(t)}{dt} \right) \right] dt, \notag \\
      &=\, \sum^n_i f_i  \, \int^{t_f}_{t_0} \left[ \left( \varphi_i(t)  \frac{dw_i(t)}{dt} + w_i(t) \frac{d\varphi_i(t)}{dt} \right) \right.  \notag \\
      &\quad\quad \left. - \left( \sum^n_i f_i \sum^n_k f_k \varphi_i(t)  \frac{dw_k(t)}{dt} + \sum^n_i f_i \sum^n_k f_k w_k(t) \frac{d\varphi_i(t)}{dt} \right) \right] dt, \notag \\
      &= \int^{t_f}_{t_0} \left( \sum^n_i f_i  \,  \frac{d}{dt}\left( \varphi_i(t)  \cdot w_i(t) \right)  
      - \sum^n_i f_i \sum^n_k f_k  \, \frac{d}{dt}\left( \varphi_k(t)  \cdot w_i(t) \right) \right)dt . \label{eq:proof_max_selection}
\end{align}
  Note that expression \eqref{eq:proof_max_selection} above represents the total possible covariance between changes in fitness and changes in property value (maximum possible selection effect). This is clear when the expression is rewritten in the following form:
  \begin{align}  
    \int^{t_f}_{t_0} \frac{d}{dt} \left[ \sum^n_i f_i   w_i(t)\,  \left( \varphi_i(t)   
      -  \sum^n_k f_k  \, \varphi_k(t)  \right) \right]dt.
  \end{align}
  The maximum possible selection effect has now been shown here to be equal to the sum of the covariance subcomponents of both $\overline{V}$ and $\overline{T}$ in Eq. \eqref{eq:proof_sum_cov}. Continuing from \eqref{eq:proof_max_selection}, (and noting that $w(t_0)=1$) gives us
    \begin{align}  
      S  +\, \substack{ \text{covariance }\\ \text{term of} }\,\overline{T} \, &=\int^{t_f}_{t_0} \left( \sum^n_i f_i  \,  \frac{d}{dt}\left( \varphi_i(t)  \cdot w_i(t) \right)  
      - \sum^n_i f_i \sum^n_k f_k  \, \frac{d}{dt}\left( \varphi_k(t)  \cdot w_i(t) \right) \right)dt , \notag \\
      &\,=\,  \sum^n_i f_i  \, \int^{t_f}_{t_0} d\, \left( \varphi_i(t)  \cdot w_i(t) \right)  
      - \sum^n_i f_i \sum^n_k f_k  \, \int^{t_f}_{t_0}  d\, \left( \varphi_k(t)  \cdot w_i(t) \right)  , \notag \\
      &\,=\,  \sum^n_i f_i  \, \left( \varphi_i(t_f)  \cdot w_i(t_f) - \varphi_i(t_0)  \cdot w_i(t_0) \right)  
       \notag \\
       &\qquad\qquad\quad - \sum^n_i f_i \sum^n_k f_k  \,   \big( \varphi_k(t_f)  \cdot w_i(t_f) -\varphi_k(t_0)  \cdot w_i(t_0)\big)  , \notag    \\
       &\,=\,  \sum^n_i f_i  \,  \varphi_i' \, w_i  - \sum^n_i f_i \,  w_i \sum^n_k f_k  \, \varphi_k' , \notag \\
       &\,=\,  \sum^n_i f_i  \,  w_i \left( \varphi'_i  -  \sum^n_k f_k  \, \varphi_k'\right) , \notag \\
       &\,=\,  \mathrm{Cov}[W, \Phi']. \label{eq:proof_max_selection2}
\end{align}
We have now proven that the path-independent expression $\mathrm{Cov}[W, \Phi']$ quantifies the maximum selection effect, which in turn is equivalent to the sum of $S$ and the covariance component of $\overline{T}$.
\end{proof}
\end{tcolorbox}
\setcounter{equation}{\value{savenumber}} \renewcommand{\theequation}{\thesection.\arabic{equation}}

\setcounter{equation}{0} \renewcommand{\theequation}{\thesection.\arabic{equation}}

\section{The selectional Price equation and the \\non-measurability of total evolutionary change} \label{note_nonmeasurable_P}
\paragraph*{The quantification of total evolutionary change, $P$, represented by the LHS of the selectional Price equation, $P=S+\overline{T}$, is itself non-identifiable and thus non-measurable (similar to the partitioned terms $S$ and $\overline{T}$). This means that every term in the selectional form of the Price equation is unknowable without full knowledge of the path of system change. This implies that the expression for the selectional Price partition is not so much an identity than a straightforward path-contingent measurement.}\phantom{text}

Recall that for the fundamental or variational partitioning, $\Delta \phi =V+T$, the total change $\Delta \phi$ is path-independent even though its partitioned components $V$ and $T$ are path-dependent, allowing us to at least have confidence in the measure obtained for the total system change when knowing the initial and final states. For the general selectional Price equation, however, it turns out that not only are the partitioned components $S$ and  $\overline{T}$ path-dependent, but so is the total evolutionary change measured, $P$. 

This implies that whenever the original or classic form of the Price equation, $P^*= S^*+\overline{T^*}$,  was used, not only was the quantification of the individual partitioned terms $S^*$ and $\overline{T^*}$ incorrect (aside from the special case of $V\rightarrow T$), but so was the measurement of total evolutionary change $P^*$. In other words,  \emph{none of the terms on either side of the classic selectional Price equation appear to measure any evolutionary change that has actually occurred in a system} -- nor do they represent any descriptive categories of real change.  (See Box 2 below for proof of the non-measurability of $P$ as path-independent change.) 

Whatever hope may have been held for at least the total measured change ($S^*+ \overline{T^*}$) being meaningful, despite the individual partitioned components of the classic Price equation being incorrect,   can now  no longer be maintained. Consequently, there can be no hope of using special models or biological assumptions to shift or reassign quantities between $V^*$ and $\overline{T^*}$ as a way of solving their non-measurability issue (see Note \ref{note_causal_model}). 

On the other hand, because the \emph{true} evolutionary change, as given by the LHS of $P$, does not represent a net change in some system state that is expressible independent of the path taken (Box 2), but is, rather, a total that can only be measured or determined \emph{a posteriori} and not partitioned \emph{a priori}, the very purpose of the Price equation as a partitioning formula is negated. 

\renewcommand{\theequation}{P2.\arabic{equation}}
\begin{tcolorbox}[breakable, enhanced] 
    \centerline{\textbf{Box 2}} 
    \centerline{\textbf{Proof: }}
    \centerline{\textbf{Non-measurability of the selectional Price equation }}

    \begin{proposition} The selectional Price equation, $P$, is incapable of measuring the total property (evolutionary) change a system has undergone without full knowledge of the trajectory of each and every entity/group composing the system,  as there exists no possible state function $F$ for the property, such that $P=\Delta F = \int_{F_1}^{F_2}dF$ will hold (all changes defined by $P$ occur in a non-conservative vector field and are thus path-dependent).  
    \end{proposition}
    \setcounter{savenumber}{\value{equation}}\setcounter{equation}{0}%
    \begin{proof}
    For $P$ to represent a measure of path-independent change of some system property $F$, then $F$ will by definition be a state function, and any change $dF$ will be representable in \emph{exact} (total) differential form. If we write out $dF$ in differential form, $dF=\delta S +\delta \overline{T}$, we get
    \begin{align} \label{eq:p_diff_form}
      dF(w_1,\,w_2,\ldots,\, w_n, \,\varphi_1,\,  \varphi_2,\ldots,\, \varphi_n ) \;=\; \sum_i^n M_i \, dw_i \; + \; \sum_i^n\, N_i \,d\varphi_i .
    \end{align}
    From Eq. \eqref{eq:general_S} we know that $\sum_i M_i dw_i = \sum_i f_i \varphi_i dw_i - \sum_i f_i \varphi_i \sum_k f_k dw_k$. This gives us
    \begin{align}
      M_i =&\;  f_i (\varphi_i  -  \sum_k f_k \varphi_k).
    \end{align}
    Similarly, for $N_i$ (Eq. \eqref{eq:general_T} in Note \ref{note_gen_price}), 
    \begin{align}
        N_i = &\;  f_i w_i.
    \end{align}

    To show that Eq. \eqref{eq:p_diff_form} can be written in exact differential form we can use the component test for exactness to determine if the mixed partial derivatives on the RHS of Eq. \eqref{eq:p_diff_form} commute. Using this test will show $dF=\sum_i M_idw_i +\sum_i N_i d\varphi_i$  to be an exact differential (on a connected/simply connected domain) if and only if
    \begin{align}
       \text{(i.)} \quad\quad\quad\quad\quad\quad\quad\quad \;\frac{\partial M_i}{\partial w_j} \;= \;  \frac{\partial M_j}{\partial w_i} \quad\quad\quad\quad\quad (\text{for all $i\neq j$}),
    \end{align}
    \begin{align}
       \text{(ii.)} \quad\quad\quad\quad\quad\quad\quad\quad \;\frac{\partial N_i}{\partial \varphi_j} \;= \;  \frac{\partial N_j}{\partial \varphi_i} \quad\quad\quad\quad\quad (\text{for all $i\neq j$}),
    \end{align}    
    \begin{align}
       \text{(iii.)} \quad\quad\quad\quad\quad\quad\quad\quad \;\frac{\partial M_i}{\partial \varphi_j} \;= \;  \frac{\partial N_j}{\partial w_i} \quad\quad\quad\quad\quad (\text{for all $i$ \& $j$}).
    \end{align} 
    In other words, there should be an $F$ such that  $M_i= \frac{\partial F}{\partial w_i}$ and $N_i= \frac{\partial F}{\partial \varphi_i}$ hold, and where the mixed partial derivatives of $F$ should commute (as per Clairaut's theorem). 

    For case (i) we have
    \begin{align}
       \quad\quad\quad\quad \frac{\partial M_i}{\partial w_j} \;= \;  \frac{\partial M_j}{\partial w_i} =0 \quad\quad\quad(\text{$\forall i\neq j$}).
    \end{align} 
    For case (ii),
    \begin{align}
       \quad\quad\quad\quad \frac{\partial N_i}{\partial \varphi_j} \;= \;  \frac{\partial N_j}{\partial \varphi_i} =0\quad\quad\quad (\text{$\forall i\neq j$}).
    \end{align}     
    However, for case (iii),
    \begin{align}
    \quad\quad\quad\quad \frac{\partial M_i}{\partial \varphi_j} &=
    \begin{dcases}
    f_i (1-f_i), & \text{for $i=j$}  \\
    -f_if_j,              & \text{for $i\neq j$}
\end{dcases} \quad ,&{}
\end{align}   
and    \begin{align}
    \quad\quad\quad  \frac{\partial N_j}{\partial w_i} &=
    \begin{dcases}
    f_i, & \text{for $i=j$}  \\
    0,              & \text{for $i\neq j$}
\end{dcases} \quad .&{}
\end{align}  
Thus condition (iii) does not hold,
\begin{align}
        \frac{\partial M_i}{\partial \varphi_j} \;\neq \;  \frac{\partial N_j}{\partial w_i} \quad\quad\quad (\text{$\forall i,j$}).
    \end{align} 
Therefore, $dF$ cannot be represented in exact differential form and $F$ is not a state function, which means that for the selectional Price equation to quantify any total system change would require tracking the full path of system change, and not simply the difference between the initial and final states (i.e., $P=\int \delta F$).
  \end{proof}
\end{tcolorbox}
\setcounter{equation}{\value{savenumber}} \renewcommand{\theequation}{\thesection.\arabic{equation}}

\setcounter{equation}{0} \renewcommand{\theequation}{\thesection.\arabic{equation}}

\section{The actual change quantified by the LHS term,\\ $P^*$, in the classic Price equation } \label{note_true_P*_LHS}

\paragraph*{Since it has now been proven that the total evolutionary change, $P$, on the LHS of the general price equation is non-identifiable, and is thus \emph{a priori} non-measurable, the question then arises as to what exactly is being measured by the LHS expression of the classic Price equation, $P^* = \overline{w}\,( \overline{w_{_\mathrm{rel}}  \, \varphi'}  -   \overline{\varphi_0} )$. It turns out the total property change quantified by the LHS term $P^*$ is not a measure of the effect of total evolutionary change, but a combination of both evolutionary and non-evolutionary effects.} \phantom{text}

The  LHS of the classic selectional Price equation is $P^* = \overline{w}\,( \overline{w_{_\mathrm{rel}}  \, \varphi'}  -   \overline{\varphi_0} )$, where $( \overline{w_{_\mathrm{rel}}  \, \varphi'}  -   \overline{\varphi_0} )$ can be seen as the net change in the average property value between the initial and final states  (note that the \emph{average} in each state here is scaled relative to the total number of individuals in each state, i.e., the initial, $\sum x_{0_i}$, and final, $\sum x'_i$, states, respectively). The LHS term $P^*$ represents a change in state and will hold regardless of the path of system change. However, if, as we have proven, the true total evolutionary change is non-measurable, and thus cannot be represented as a simple change in state, the question then arises as to what exactly was being measured by the expression for $P^*$ all this time. 

The net change in the average property was assumed for most of the last century to be a measure of the total evolutionary change  (broadly speaking) that occurred in a system (i.e., selection and transformation). It turns out this assumption only holds in special cases, most notably when all system change occurs in a strict sequential order: first variational change, then transformational change, $V\rightarrow T$. Without knowing the full path of system change, or in other words,  the functional relationship between changes in all state variables $x_i$ and $\varphi_i$,  the total evolutionary change will not be measurable and cannot be assumed to be equal, in general, to the net change in the average property. This means that net change represented by $P^*$ will be due to the effects of both evolutionary and non-evolutionary changes. 

We can take the general form of the selectional Price equation, $P+S+\overline{T}$, and then rearrange the terms seen in Eqs.  \eqref{eq:general_P}-\eqref{eq:general_P_LHS} to derive the \emph{true} expression for the changes measured by the LHS of $P^*$ (which for convenience we will represent here as $\overline{w}\Delta\overline{\varphi}$):
\begin{align} \label{eq:true_LHS}
      \overline{w}\,\Delta\overline{\varphi}  &\;\;=\;\;     S \;\; \; +\;\; \; \overline{T} \notag \\
      & \quad\quad \;\; \; +\;\; \; \left[\sum^n_i f_i \;\int^{t_f}_{t_0}  \varphi_i(t) \, \sum^n_{k=1} f_k \, \frac{dw_k(t)}{dt} dt \; - \; \overline{\varphi_0}\left(\overline{w}-1\right) \right],
\end{align}
where $S$ and $\overline{T}$ are given by
\begin{align}  
      S \,&=\,\sum^n_i \int^{t_f}_{t_0} f_i\,\varphi_i(t) \left(\; \frac{dw_i(t)}{dt} \,-\,  \sum^n_k f_k\,\frac{dw_k(t)}{dt}\right) dt, \notag
\end{align}
and
\begin{align} 
      \overline{T} \,&=\, \sum_i f_i\;\int^{t_f}_{t_0} w_i(t)\;\frac{d \varphi_i(t)}{dt}\, dt . \notag
\end{align}

Expression \eqref{eq:true_LHS} illustrates how the LHS expression for the classic selectional Price equation, $\overline{w}\Delta\overline{\varphi}$, is in reality equal to the true (and unknown) evolutionary change given by $S + \overline{T}$, plus additional path-dependent changes represented by the third term on the RHS of Eq. \eqref{eq:true_LHS}, minus a path-independent change of state (fourth term). Since the first three terms on the RHS of Eq. \eqref{eq:true_LHS} are path-dependent, the change represented by the shift in the average property value,  $\overline{w}\Delta\overline{\varphi}$,  cannot be partitioned \emph{a priori} without knowledge of the full path of system change, that is, without knowing the functional relationship between the changes in state variable $x$ and state variable $\varphi$. 

The bracketed third and fourth terms on the RHS of \eqref{eq:true_LHS} can be understood as the effects of path-dependent change arising from the net average expansion (or contraction) of the system as a whole, $E_{\mathrm{net}}$, 
\begin{align} \label{eq:}
  E_{\mathrm{net}} \;\;&= \;\; \sum^n_i f_i \;\int^{t_f}_{t_0}  \varphi_i(t) \, \sum^n_{k=1} f_k \, \frac{dw_k(t)}{dt} dt \;\;\; - \;\;\; \overline{\varphi_0}\left(\overline{w}-1\right).
\end{align}
Writing out expression \eqref{eq:true_LHS} as 
\begin{align} \label{eq:true_LHS_simple}
      \overline{w}\;\Delta\overline{\varphi} \;\; &=\;\; S \;\;+\;\; \overline{T} \;\;+\;\; E_{\mathrm{net}},  
\end{align}
helps clarify how the LHS expression of $P^*$ is equivalent to the sum of several evolutionary ($S+\overline{T}$) and non-evolutionary ($E_{\mathrm{net}}$) path-dependent terms.

Note that if the total system change can be described by the path $V\rightarrow T$, then $S$ becomes $S^*= \mathrm{Cov}[W, \Phi]$, and $\overline{T}$ becomes $\overline{T^*}=\overline{w\cdot\Delta\varphi}$, while the bracketed third and fourth terms on the RHS of \eqref{eq:true_LHS} vanish,  giving us the classic form of the selectional Price equation $P^*= S^* +\overline{T^*}$. What this also demonstrates is that the classic Price equation cannot be properly considered an identity, but only an equation which holds under special or exceptional conditions -- conditions which cannot be known or assumed to hold \emph{a priori}. 

\subsection*{Discussion and Conclusions}

For the selectional Price equation, not only are the partitioned changes $S$ and $\overline{T}$  non-identifiable (as was $V$ and $T$ in the variational partitioning case) but, surprisingly, so is the total evolutionary change $P$. This result suggests that the original or classic form of the selectional Price expression, $P^* = S^* + \overline{T^*}$, should not be considered (as was always assumed) a tautology or an identity (something that always holds), as opposed to a special case of an equality between two types of changes holding under special conditions. The path-dependency for the total change $P$ thus cuts the Gordian knot of the old dilemma as to whether the classic selectional Price equation is an identity that is merely trivial, or an identity (whether trivial or not) that can still be useful as a framework for describing and classifying evolutionary change: it appears to be neither. 

The selectional Price partitioning fails regardless of how one approaches the expression. For example, if we are interested in the true values of the partitioned terms $S$ and $\overline{T}$, then starting on  the RHS of the \emph{general} Price equation we find that, since both of the terms are non-identifiable (path-dependent), it will be impossible to quantify either of them from initial and final conditions. Furthermore, since the total sum of the two terms, $P$, is itself path-dependent, there will not be a \emph{total} to partition, nor some known quantity that can be subdivided using biological assumptions into components  $S$ and $\overline{T}$. The true total evolutionary change $P$ is \emph{a priori} unknowable and can only be determined in an \emph{a posteriori} manner by direct measurement of the system's trajectory. This negates the purpose of the Price equation as a partitioning identity, and renders it as nothing more that a path-contingent measurement of change.   

On the other hand, if we wanted to determine what change was actually being quantified by the LHS of the \emph{classic} Price equation, $P^*$, we would find that it was not a measure of total evolutionary change, as had  always been assumed. The LHS of $P^*$ is equal, not only to the unknown (path-dependent) effects of real evolutionary changes $S$ and $\overline{T}$, but also to the path-dependent effects of the net average expansion (or contraction) of the system as a whole, $E_{\mathrm{net}}$, 
\begin{align} 
      P^* \;=\; S^* \;+\; \overline{T^*} \;\; =\;\; S \;\;+\;\; \overline{T} \;\;+\;\; E_{\mathrm{net}}. \notag
\end{align}
Given that the LHS of $P^*$ is not a total that simply measures the effects of evolutionary change, but a sum of several evolutionary and non-evolutionary path-dependent terms, one cannot, once again, hope to use biological assumptions or models to determine the true values of selection and transformation by shifting quantities between the classic expressions $S^*$ and $\overline{T^*}$. 

These facts render the classic form of the selectional Price expression, $P^*= S^* + \overline{T^*}$,  a mathematical \emph{non}-identity -- a simple equation that establishes a conditional equality that only holds under particular circumstances. This, perhaps, is the most epistemically unsettling consequence of the demonstrations presented here: for the better part of the last century no real or meaningful measurements were made using this expression, nor actual changes quantified.

\bibliographystyle{ecology_letters}
\bibliography{pillai_2025_biblio.bib}

\end{document}